\documentclass[aps,prl,10pt,twocolumn]{revtex4-2}
\usepackage{blindtext}
\usepackage{amsmath,amsthm,amsfonts,amssymb,amscd}
\usepackage{verbatim}
\usepackage{mathrsfs}
\usepackage[svgnames,table,dvipsnames]{xcolor}
\usepackage{graphicx}
\usepackage{listings}
\usepackage{tikz}
\allowdisplaybreaks
\usetikzlibrary{decorations.text}
\usepackage{subfiles}
\usepackage{physics}
\usepackage{pgfplots}
\usetikzlibrary{arrows}
\usetikzlibrary{intersections, pgfplots.fillbetween}
\usepackage{epigraph} 
\usepackage{booktabs}
\usepackage[colorlinks=true,linkcolor=blue,allcolors=blue,citecolor=blue]{hyperref}
\usepackage{float}
\usepackage{mathtools}
\usepackage{caption}
\usepackage{subcaption}
\usepackage{bm}
\usepackage[capitalise]{cleveref}
\usepackage[export]{adjustbox}
\newcommand{\pd}{\partial}

\definecolor{myblack}{RGB}{28,19,20}
\definecolor{myorange}{rgb}{1.0,0.55,0.0}
\definecolor{skyblue1}{RGB}{170, 220, 255}
\definecolor{darkblue1}{RGB}{0, 0, 139}
\definecolor{mydarkorange}{RGB}{152, 62, 25}
\definecolor{myred}{rgb}{0.55,0.0,0.0}

\makeatletter
\def\maketitle{
\@author@finish
\title@column\titleblock@produce
\suppressfloats[t]}
\makeatother

\begin{document}
\title{Coalescence via mean curvature flow}
\author{Luke Neville}
\email{lajn@mit.edu}
\affiliation{Department of Physics, Massachusetts Institute of Technology, Cambridge, Massachusetts 02139, USA}

\begin{abstract}
We perform an asymptotic analysis of the early stages of coalescence, as driven by mean curvature flow. Our results, which we verify through simulation, provide an accurate approximation for the rate of coalescence in both two and three dimensions, as well as the entire drop shape at early times after reconnection. In particular, we find that the size of the bridge connecting the drops grows in time as $t^{1/3}$, which is in agreement with experimental data.


\end{abstract}

\maketitle

\begin{figure}[t]
    \begin{tikzpicture}
    \node[] at (0,0) {
    \includegraphics[width=0.4\columnwidth]{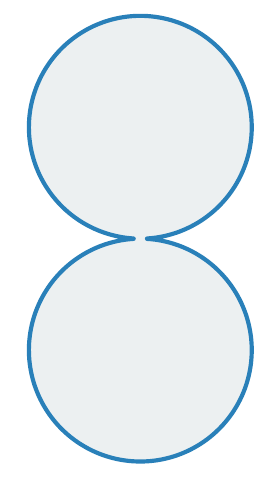}};
    \node[] at (4,0) {
    \includegraphics[width=0.4\columnwidth]{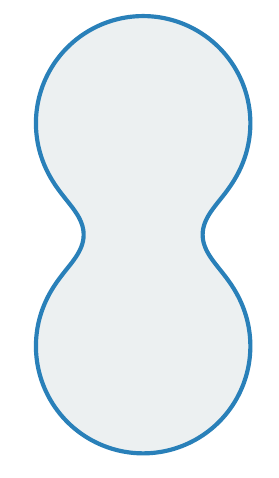}};
    \draw[to-to,dashed,very thick] (-1,-0.35) -- (-1,0.4);
    \node[] at (-1.3,0.04){$2h$};
    \node[] at (-2,2.8){(a)};
    \node[] at (-2,-3){(c)};
    \node[] at (2.3,2.8){(b)};
    \draw[to-to,dashed,very thick] (3.5,0.04) -- (4.6,0.04);
     \node[] at (4.05,0.3){$2r_0$};
     \draw[to-to,dashed,very thick] (0.04,0.04) -- (0.04,2.8);
     \node[] at (-.3,1.42){$2R$};
     \node[] at (2,-5.5) {
    \includegraphics[width=0.8\columnwidth]{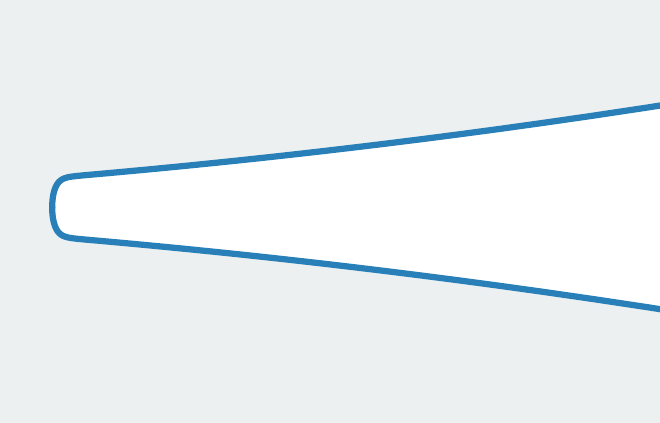}};
    \filldraw (-1.2,-5.48) circle (.3em);
    \draw[-stealth, very thick] (-1.2,-5.48) -- (5,-5.48);
    \draw[-stealth, very thick] (-1.2,-5.48) -- (-1.2,-3.48);
    \node[] at (5,-5.7){$x$};
    \node[] at (-0.9,-3.58){$y$};
    \draw[to-to, dashed, very thick] (4.5,-5.4) --(4.5,-4.6);
    \node[] at(5.02,-5){$h(x,t)$};
    \draw[very thick, -stealth] (-.8,-6.4)to(-.8,-5.9);
    \draw[very thick, -stealth] (-.8,-4.5)to(-.8,-5);
    \node[] at (-.8,-6.6){$2r_c$};
    \end{tikzpicture}
    \caption{Geometry of the coalescence problem, with drops of radius $R$ connected over a bridge of half-width $r_0$. The spacing between the drops is denotes $2h$. (a) shows the drops at early times after reconnection, (b) shows the drops after some time, where the lack of area conservation has caused them to shrink, and (c) shows a close-up of the bridge near $x=r_0$. All figures are taken from simulations of coalescence. }
    \label{fig: coalescence}
\end{figure}

The problem of coalescence, which describes how two drops come together to form one, has now been solved in a wide range of physical settings \cite{brandao2026theory,eggers2025coalescence,hopper1990plane,eggers1998surfacediffcoalescence,duchemin2003inviscid,neville2026anomalous}. As a result of this systematic attack, it has become clear that drop coalescence has a unified asymptotic structure at early times, with the entire problem split into a hierarchy of three sub-problems each valid at a different scale, yet consistent with one another \cite{munro2019coalescence,gillow1998codimension,brandao2026theory,eggers2025coalescence}. The smallest length scale in the problem, as defined by the radius of curvature where the drops touch, is the region of highest curvature and hence drives the entire motion. This motion is then resisted by the dynamics on the next largest scale, which is given by the radius $r_0$ (or half-width in two dimensions) of the bridge over which the drops are connected (see \cref{fig: coalescence}). Finally, this evolution must remain consistent with the overall dynamics of the two drops, which occurs on the largest scale set by their initial radius $R$. This three scale structure means that coalescence, while perhaps evolving according to some type of scaling law, is not exactly self-similar at early times \cite{eggers2025coalescence,eggersfontelosbook}.

Unfortunately, this asymptotic structure can be rather obscured when solving coalescence problems as one becomes overcome by technical complications; for example, the difficulties in solving the Stokes equations at each scale when looking at viscous coalescence \cite{brandao2026theory,hopper1990plane}. It therefore seems advantageous to find a problem without too much technical difficulty, but that instead contains the essence of the asymptotic approach. Thankfully, such a problem is found by considering coalescence via mean curvature flow, which is not only of theoretical interest, but describes the dynamics of both Ising magnets \cite{krapivsky2010kinetic}, and helium crystals at rather low temperatures \cite{ishiguro2004coalescence,ishiguro2007dripping}. 

A similar three dimensional problem has in fact been considered before by Maris \cite{maris2003analysis}, however the solution method was rather heuristic and did not reveal the asymptotic structure. Moreover, the numerical results of Maris were not precise enough to check the scaling, nor the predicted shape of the drops. We shall see that Maris's prediction for the rate of coalescence, as given by $r_0(t)$ is correct, however our prediction for the shape will be slightly different. We confirm these predictions numerically using detailed simulations of coalescence starting at $r_0=10^{-4}$, which gives at least three decades of agreement between our theory and the numerical results. These results reveal that mean curvature driven coalescence is asymptotically equivalent in both two and three dimensions, with the drop shape and dynamics of $r_0(t)$ identical at early times.

\section{Asymptotic analysis}

The normal velocity $v$, of a surface evolving according to mean curvature flow, is given by
\begin{equation}
    v=-\mu \kappa,
    \label{eqn: mean curvature flow}
\end{equation}
where $\mu$ is a mobility coefficient, and $\kappa$ is the curvature, defined positive whenever the domain is closed and convex \cite{krapivsky2010kinetic}. These equations -- which are stable for positive $\mu$ only -- lead to a reduction of surface area without conserving volume. We therefore expect the drops to initially coalescence into a single drop, before evaporating away to nothing \cite{krapivsky2010kinetic}. The initial geometry for coalescence consists of two drops of radius $R$ connected at a single point along their line of centres, and so is topologically singular \cite{eggersfontelosbook}. A short amount of time after contact, these drops will no longer be connected at a single point, but rather over a small bridge of half-width $r_0$ (see \cref{fig: coalescence}). The speed at which this bridge expands will, according to \eqref{eqn: mean curvature flow}, be equal to $\mu/r_c$, where $r_c$ is the radius of curvature at the tip of the bridge at $x=r_0$.  Given the initially small radius of curvature, we expect this motion to be extremely fast.

To make these arguments precise, we now perform a matched asymptotic analysis of the coalescence problem, separately treating the region right near the tip of the bridge, as well as the regions further away. Our goal will be to determine both the rate of coalescence, as given by $r_0(t)$, as well as the shape of the entire drop. We expect this asymptotic analysis to be valid whenever there is sufficient scale separation between the bridge and the drop, i.e. $r_0\ll R$, and later on will see that the approximations are good whenever $r_0/R < 0.1$. The structure of this asymptotic analysis is similar to that used in the analysis of other coalescence problems \cite{brandao2026theory}, but is rather easier because the equations are entirely local. To ease presentation, we find it helpful to non-dimensionalise all lengths with $R$, and all times with $R^2/\mu$, so that all parameters drop out of \eqref{eqn: mean curvature flow}. Limiting ourselves to two-dimensions for the moment, we work with  Cartesian coordinates centred at the midpoint between the drops, and parametrise the top surface of the drops by $y=h(x,t)$ (see \cref{fig: coalescence}). Within this description \eqref{eqn: mean curvature flow} becomes \cite{eggersfontelosbook}
\begin{equation}
    \pd_t h = \frac{\pd_x^2 h}{1+(\pd_x h)^2},
    \label{eqn: h equation}
\end{equation}
which is our central equation to understand coalescence. The rest of the paper is devoted to an asymptotic analysis of \eqref{eqn: h equation}.

\subsection{Tip of the bridge}

Seeing as coalescence is driven outwards from the smallest scales, we start our analysis at the tip of the bridge near $x=r_0$. In this region all lengths are on the order of the tips radius of curvature, $r_c$. It is therefore helpful to introduce the following scaled variables 
\begin{equation}
    x= r_0 + r_cX,\quad h(x,t) = r_c H(X),
    \label{eqn: tip variables}
\end{equation}
where we have pushed all time dependence of the shape into $r_0$ and $r_c$. Inserting this into \eqref{eqn: h equation}, we find 
\begin{equation}
    \dot{r}_c(H-XH')-\dot{r}_0 H' = \frac{1}{r_c}\frac{H''}{1+H'^2},
\end{equation}
where we have used primes for $X$ derivatives. At early times we expect that $r_c\ll r_0$, so we can drop the left-hand term in favour of the others. Moreover, we know that $\dot{r}_0=1/r_c$ (in dimensionless units), so
\begin{equation}
    -H' = \frac{H''}{1+H'^2},
\end{equation}
which can be solved by direct integration. The solution
\begin{equation}
    H(X) = \arctan\sqrt{e^{2X}-1},
    \label{eqn: tip solution}
\end{equation}
has had all constants fixed by requiring that $H$ has unit curvature at $X=0$. This approximation is locally valid near the tip when $x\approx r_0$, but must be replaced by another approximation at distances larger than $r_c$ from the tip; we find this next approximation now.

\subsection{Bridge region}

After the tip, the next largest scale is the half-width of the bridge, $r_0$. The characteristic value of $h$ in this region can be found by realising that before coalescence begins, the drops are two perfect circles with $h(x)=1-\sqrt{1-x^2}$. Expanding this near the tip at $x=1$, we find $h\sim x^2/2$ and so $h$ must have a characteristic scale $r_0^2/2$ in the bridge region. With this scaling, we introduce bridge variables 
\begin{equation}
    x=r_0\xi,\quad h = \frac{r_0^2}{2}B\left(\xi \right),
\end{equation}
and substitute them into \eqref{eqn: h equation}. Using the chain rule, this gives the nonlinear bridge equation
\begin{equation}
    r_0\dot{r}_0\left(B - \frac{\xi}{2}B' \right) = \frac{B''}{1+r_0^2 B'^2/4}, 
    \label{eqn: bridge equation}
\end{equation}
which must be solved. If $r_0$ grows sub-linearly in time, then the left-hand term will be dominant over the right at early times. This implies that curvature is negligible on the bridge scale at early times, a statement which carries over to all coalescence problems we know of \cite{brandao2026theory,munro2019coalescence,gillow1998codimension,neville2026anomalous} . Dropping this right term, we integrate up once to get 
\begin{equation}
    B = \xi^2.
    \label{eqn: bridge solution}
\end{equation}
Seeing that \eqref{eqn: bridge solution} is precisely the expansion of the initial drop shape $h(x)=1-\sqrt{1-x^2}$, we see that the shape of the drops on the largest scale, $R$, are stuck at their initial value at early times. This freezing of the initial condition can be understood by realising that the curvature on the scale of the drops is given by unity in dimensionless units, and so they shrink with speed one. This is much smaller than the $\dot{r}_0=1/r_c$ at early times, and so can be neglected.

\subsection{Matching}

Having succeeded in finding the approximations to the drop shape in each region, we now match them together to determine the relation between $r_c$ and $r_0$. We do this using Van Dyke's matching rule \cite{hinch1991perturbation}, requiring that the large $X$ asymptotics in the tip region match onto the tip solution near $x=r_0$. Using \eqref{eqn: tip solution} and \eqref{eqn: bridge solution}, we find the two approximations
\begin{equation}
    h_{\text{tip}}\sim \frac{ \pi r_c}{2},\quad h_{\text{bridge}}\sim \frac{r_0^2}{2},
    \label{eqn: h overlap}
\end{equation}
which must agree for our asymptotics to be consistent. Equating the two gives the radius of curvature as $r_c =  r_0^2/\pi$, which is smaller than $r_0$, as required. Moreover, using $\dot{r}_0=1/r_c$, we get 
\begin{equation}
    \dot{r}_0 = \frac{\pi}{ r_0^2}\implies r_0(t) = (3\pi t)^{1/3},
    \label{eqn: scaling law}
\end{equation}
which is indeed sublinear in time, in agreement with our argument leading to \eqref{eqn: bridge equation}. This growth rate is precisely that derived by Maris for the three dimensional problem using more heuristic methods \cite{maris2003analysis}, and agrees with the experimental results on helium crystals \cite{ishiguro2004coalescence}

\begin{figure}[!t]
    \includegraphics[width=\columnwidth]{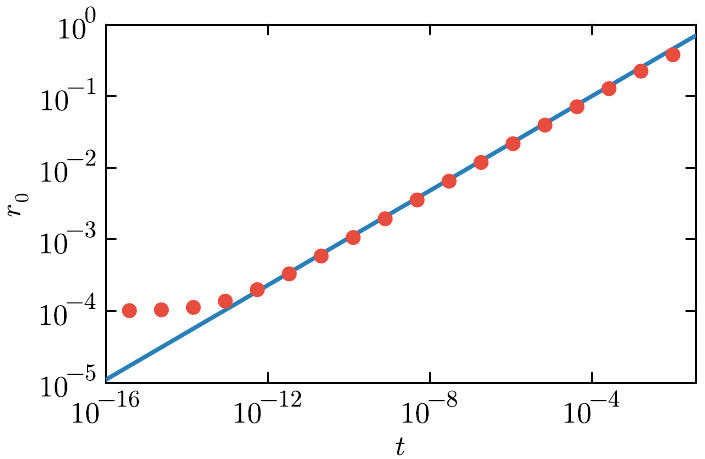}
    \caption{Confirmation of the scaling theory \eqref{eqn: scaling law}, with the theoretical prediction shown in blue, and the numerical results shown in dashed red. The agreement between theory in simulation is good over nearly four decades in $r_0$, with deviations arising only when $r_0\approx 10^{-1}$.}
    \label{fig: scaling}
\end{figure}

Having established the scaling of $r_0$, we use the approximations \eqref{eqn: tip solution} and \eqref{eqn: bridge solution} to construct a uniform approximation, valid over the entire drop. Again using Van Dyke's rule \cite{hinch1991perturbation}, this is found by adding the solutions in both regions and subtracting off the common overlap \eqref{eqn: h overlap}. This gives
\begin{equation}
    h_{\text{composite}} = \frac{r_0^2}{\pi}\arctan \sqrt{e^{2\pi(x-r_0)/r_0^2}-1} + \frac{x^2}{2} - \frac{r_0^2}{2},
    \label{eqn: composite approx}
\end{equation}
which we soon verify. The problem of coalescence via mean curvature flow is now fully specified, having established both the time dependence of the bridge radius $r_0$ in \eqref{eqn: scaling law}, as well as the shape of the drops, as given by \eqref{eqn: composite approx}.

\section{Numerical results}

\begin{figure*}
\centering
\begin{tikzpicture}
    \node[] at (0,0){\includegraphics[width=\columnwidth]{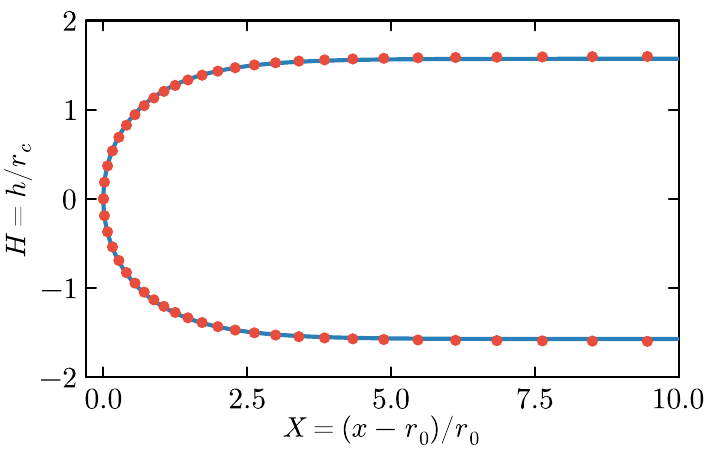}};
    \node[] at (8.7,0){\includegraphics[width=\columnwidth]{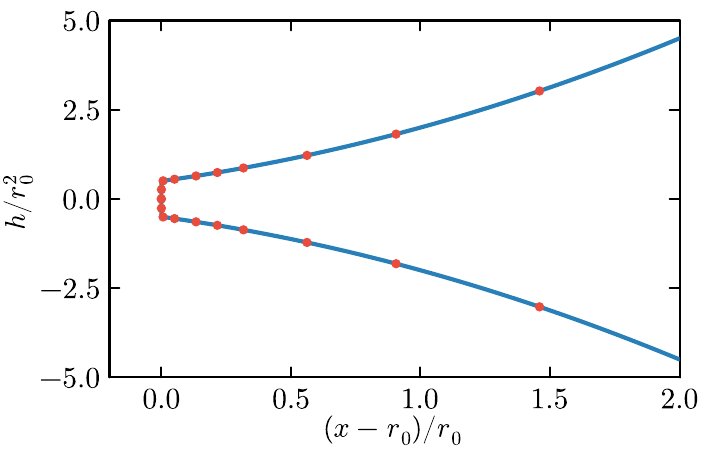}};
    \node[] at (-4,3){(a)};
    \node[] at (4.7,3){(b)};
\end{tikzpicture}
    \caption{Confirmation of our theory, with predictions shown in blue and numerical results in red. (a) The shape of the drop from numerical simulations, when re-expressed in tip coordinates collapsed perfectly onto our prediction \eqref{eqn: tip solution}. (b) The entire shape of the drop near coalescence collapses onto the composite approximation \eqref{eqn: composite approx}. In both, the data is taken when $r_0=10^{-3}.$ }
    \label{fig: shapes}
\end{figure*}

To test our results we performed numerical simulations of mean curvature flow \eqref{eqn: mean curvature flow} starting at $r_0=10^{-4}$ to ensure enough decades of scaling. To initialise the system we used Hopper's exact solution to the Stokes coalescence problem \cite{hopper1990plane}, which has the advantage of being smooth for arbitrarily small $r_0$. In our simulations the shape of the drop was parametrised by arclength, and we reduced the cost of numerical integration by using a non-uniform grid that was very fine near the tip, but slowly became coarse as the tip region was left. Finally, numerical stiffness was  overcome using the method of \cite{duchemin2003inviscid}, which works by adding and subtracting a diffusion term to \eqref{eqn: mean curvature flow}, before treating one explicitly while the other implicitly.

The first result of these simulations is presented in \cref{fig: scaling}, which shows our theoretical prediction for $r_0(t)$ in black and the numerical results in dashed red. The early part of the simulation data before $t=10^{-12}$ are complications due to the initial condition, but after this point the numerical results collapse very cleanly onto our predicated power law. Deviations between the theory an simulation begin to arise when $r_0\approx 10^{-1}$, which is rather good seeing that the theory is formally valid when $r_0\ll 1$.

Having established the correctness of our scaling law, we compare our theoretical predictions for the drop shapes in \cref{fig: shapes}, with numerical results again shown as red markers, and our theory shown in solid black. From \cref{fig: shapes}(a), we see that the numerical results fall exactly onto the tip solution \eqref{eqn: tip solution} when plotted as a function of the tip variables $X$ and $H$ \eqref{eqn: tip variables}. This also confirms that that $r_c=r_0^2\pi$ is the correct expression for the radius of curvature at the tip. From \cref{fig: shapes}(b), we see that our composite approximation \eqref{eqn: composite approx} also works well, with the numerical results falling perfectly on the prediction. While the tip is round on the scale $r_c$, we see from the \cref{fig: shapes}(b) that it looks extremely blunt when observed on distances on the order of $r_0$.

\section{Discussion}

We have considered the coalescence of two liquid drops via mean curvature flow, finding that the rate of coalescence follows a power law at early times with $r_0\propto t^{1/3}$ \cite{maris2003analysis}. In accordance with other recent work on coalescence dynamics \cite{eggers2025coalescence,brandao2026theory,neville2026anomalous}, we found that this coalescence rate, as well as the drop shape, could be found using a three scale matched asymptotic analysis. This implies that the drop shape is not entirely self-similar, but that it splits into three regions that are separately self-similar with respect to their own characteristic scale \cite{eggers2025coalescence,eggersfontelosbook}. Comparing these self-similar solutions to numerical simulations, we found that these results were valid when the bridge width $r_0/R<0.1$. These results demonstrate that the three-stage asymptotic structure is a unifying way of understanding drop coalescence.

In this work, we limited ourselves to the two-dimensional case, however a simple argument demonstrates carries us over to three dimensions. To see this, consider the generalisation of \eqref{eqn: h equation} to three dimensions, with $r$, the radial distance from the axis along centre of the drops, replacing $x$. Assuming axisymmetry, \eqref{eqn: mean curvature flow} becomes 
\begin{equation}
    \partial_t h = \frac{1}{r}\partial_r h + \frac{\partial_r^2 h}{1+(\partial_r h)^2},
\end{equation}
which differs from \eqref{eqn: h equation} via the first term. Following the same analysis as the main text, but adapting to cylindrical coordinates, we find that this additional term is entirely negligible in each asymptotic region. Three dimensional dynamics are thus asymptotically equivalent to the two dimensional ones at early times, which explains why Maris derived the same $t^{1/3}$ power law for the growth of $r_0$ in his analysis of the three-dimensional problem. This asymptotic equivalence is common throughout coalescence, however usually it is only the scaling exponent that remains identical, while the prefactors and shape change somewhat \cite{brandao2026theory}. Mean curvature flow is therefore somewhat special amongst coalescence, but contains many of the essential features. As a possible extension to this work one may consider forced mean-curvature flow, where the curvature driven flow is supplemented by an additional constant normal velocity, which for nearly flat surfaces is equivalent to the deterministic KPZ equation \cite{kardar}. These dynamics, however, are rather trivial as the constant speed of propagation implies $r_0\propto t$ at early times. Any interest then would come from whether there was a crossover from this linear scaling to the $t^{1/3}$ found here. Finally, one could also consider the effect of thermal fluctuations on mean curvature flow so that the dynamics are truly KPZ \cite{marsili1996stochastic}, and which are known to be important for very small drops \cite{perumanath2019droplet} .

\emph{Data Availability} -- The code used for numerical integration can be found at \cite{lukegithub} under ``mcflow".

\emph{Acknowledgements} -- I would like to thank the Gordon and Betty Moore foundation for funding this work through the Physics of Living Systems fellowship. Thanks must also go to Jens Eggers, Marco Fontelos, and Rodolfo Brandão for the many interesting conversations relating to coalescence, and fluid mechanics more generally. We would also like to dedicate this to Humphrey Maris (1939 - 2025) whose original work was a great inspiration.

\bibliography{mean_curv_coal}

\clearpage

\end{document}